\documentclass[bg]{copernicus}
\nolinenumbers

\hypersetup{
    colorlinks=true,
    citecolor=blue,
    urlcolor=blue,
    linkcolor=blue
}
\usepackage{orcidlink}
\usepackage[version=4]{mhchem}

\newcommand{\pd}[0]{\partial}

\newcommand{\der}[1]{\frac{\pd}{\pd#1}}

\newcommand{\Thiso}[0]{$^{234}\mathrm{Th}$}
\newcommand{\CDIOX}[0]{$\mathrm{CO_2}$}

\newcommand{\TE}[0]{\mathrm{TE}}

\newcommand{\POCf}[0]{\mathcal{F}_\textrm{POC}}
\newcommand{\OXYf}[0]{\mathcal{F}_\textrm{OXY}}
\newcommand{\POCc}[0]{c_\textrm{POC}}
\newcommand{\OXYc}[0]{c_\textrm{OXY}}

\begin{document}
\title{POC flux without sediment traps: estimation from autonomous oxygen concentration measurements}

\Author[1][radost.waszkiewicz@gmail.com]{Radost}{Waszkiewicz\orcidlink{0000-0002-0376-1708}}
\Author[2]{Jan}{Turczynowicz\orcidlink{0009-0002-8745-2298}}
\Author[2]{Maciej}{Lisicki\orcidlink{0000-0002-6976-0281}}

\affil[1]{Institute of Physics and Astronomy, University of Potsdam, Karl-Liebknecht-Straße 24/25, 14476 Potsdam, Germany}
\affil[2]{Faculty of Physics, University of Warsaw, Pasteura 5, 02-093 Warsaw, Poland}

\runningtitle{POC flux: estimation from oxygen concentrations}
\runningauthor{R. Waszkiewicz, J. Turczynowicz, M. Lisicki}

\received{}
\revised{}
\accepted{}
\published{}

\firstpage{1}

\maketitle

\begin{abstract}
Particulate organic carbon (POC) sinking to the depths of the ocean, also called marine snow, constitutes a downwards flux of carbon comparable in magnitude to the anthropogenic CO\textsubscript{2} emissions.
Despite its critical importance to the Earth's carbon cycle, significant uncertainty remains about both its magnitude and depth dependence.
Here, we present a method for deriving local, time-averaged, depth-dependent POC flux from existing spatiotemporal measurements of oxygen concentrations and earlier measurements of diapycnal diffusivity.
The methodology leverages the coupling between oxygen and carbon budgets through photosynthesis and respiration which, thanks to conservation laws and the flux-free condition at the surface, yields an integral representation of the POC flux.
Using a large set of historical measurements of POC flux, we validate our new method against direct measurements using both sediment traps and thorium isotope imbalance measurements. We find that the deviation between our method and historical values is comparable to the cross-measurement differences.
Our technique offers a way to obtain POC flux from autonomous remote measurements, greatly reducing measurement costs relative to existing techniques.
\end{abstract}

\section{Introduction}

The oceans play a central role in capturing anthropogenic carbon dioxide emissions, primarily through dissolution processes, resulting in a significant portion of it being stored within seawater~\citep{Broecker_1982,Sabine_2004,Sarmiento_2006}. 
A fraction of the dissolved inorganic carbon (DIC) is transformed into organic compounds by the photosynthetic activity of phytoplankton
dwelling in the well-mixed euphotic zone, which extends from the surface to a depth of about 100 m~\citep{Buesseler_2020}, and then is further converted into particulate matter known as marine snow or particulate organic carbon (POC). 
Marine snow particles form through aggregation of dead or senescent cells, detritus, organic and inorganic matter, and span many orders of magnitude in size and sinking speed~\citep{Duret_2018,Cael_2021,Clements_2022,Williams_2022}.
The primary driver of vertical mass transport into the deep ocean, known as the Biological Carbon Pump (BCP), is the sedimentation of a heterogeneous ensemble of particles~\citep{Kajihara_1971,Chase_1979,Iversen_2010,Chajwa_2024}. 
The downwards flux of POC ($\POCf$) is attenuated by the microbiological process of remineralisation~\citep{Kiorboe_2002,Iversen_2013,Lambert_2019,Alcolombri_2021,Nguyen_2022,Anderson_2023} which recirculate POC into DIC.
Field observations, described by the Martin curve~\citep{Martin_1987}, show that as little as 10\% of the carbon sediment reaches depths beyond 200 m below the euphotic zone~\citep{Buesseler_2009}, and the carbon flux decays rapidly with depth~\citep{Armstrong_2001,Buesseler_2007,Marsay_2015,Olli_2015,Giering_2017,Kenneth_2018,Middelburg_2019,Jang_2024,Takeuchi_2024}.

Direct measurements, on which much of the present understanding of marine snow relies, can be broadly split into three categories, in order of the date of development: sediment trap-based, isotope-based, and vision-based.

\begin{figure*}
    \centering
    \includegraphics[width=0.95\linewidth]{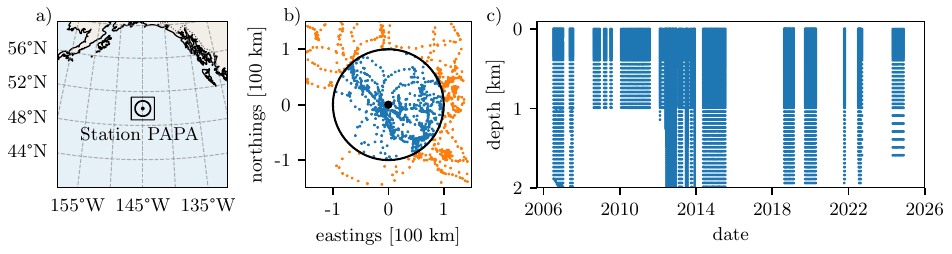}
    \caption{All data from the ARGO floats used to determine the oxygen concentration. a) Spatial distribution of floats with blue circles within $100\;\textrm{km}$ radius from the station PAPA selected for further analysis. b) Temporal distribution of measurements from floats. Horizontal stripes in c) are due to oxygen measurements being reported at discrete depth intervals by some (but not all) float types.}
    \label{fig:argo_sources}
\end{figure*}

Historically, the oldest method of measurement of $\POCf$ appears deceptively simple: marine snow is collected into a container suspended at a fixed depth with an upward facing opening, and later it is dried and weighed. Knowing the duration of the collection period and the opening cross-sectional area, $\POCf$ can be computed directly. The primary problem with this method is the need for removal of microswimmers attracted to a concentrated deposit of particulate matter. 
While newer designs strive to mitigate swimmer contamination (e.g. indented rotating sphere design~\citep{Peterson_1993}), most measurements still remove them manually under a microscope. 
Further problems arise due to a systematic disagreement between the two major families of sediment traps: the surface tethered and free-floating (or neutrally buoyant sediment traps), particularly at low values of $\POCf$. The primary cause of these deviations has been attributed to fluid flow around the traps~\citep{Estapa_2020}.

Chronologically, the second method of measuring $\POCf$ is based on the disequilibrium of \Thiso{} in the water column. It is a short lived decay product of Uranium which is present throughout ocean water~\citep{Ceballos_2022}. 
The method relies on \Thiso{} being incorporated into marine snow particles which remove it from upper layers of the ocean as they sediment. 
As long as the equilibrium concentration and ratio of \Thiso{} to $\mathrm{C}$ in the particles is known (and further, one assumes that this ratio is independent of the sedimentation speed) $\POCf$ can be back-calculated from the concentrations of radionuclides. As these values are a priori unknown these measurements require calibration with POC material captured with sediment traps, Niskin bottles or pumps ~\citep{Buesseler_2007,Lalande_2008,Buesseler_2020}. This family of methods evolved over time with other isotopes also used in the past, such as in  the $^{210}\mathrm{Po} - ^{210}\mathrm{Pb}$ method~\citep{Friedrich_2002}. Presently, \Thiso{} disequilibrium measurements are performed using a variety of protocols with a consensus on the determination of Uranium concentration based on depth-dependent salinity profiles and with the main discussion concentrated around the correct protocol for the determination of the \Thiso{}:$\mathrm{C}$ ratios~\citep{Ceballos_2022}.


The third and most recent family of methods is based on underwater imaging, particularly using the Underwater Vision Profiler (UVP)~\citep{Picheral_2010}. These methods estimate $\POCf$ by establishing an empirical relationship between particle concentration and composition obtained from images and carbon flux measured by sediment traps \citep{Guidi_2008,Mcdonnell_2012,Cram_2022}. Although UVP methods still depend on sediment trap measurements, they differ from \Thiso{}-based approaches in that they are directly calibrated against independently measured carbon flux rather than relying on concentration measurements alone.

A variety of theoretical approaches have been developed concurrently to the experimental techniques. While different in scope, many of these methods attempt to construct global maps of carbon export or transfer efficiency, typically based on phenomenological relationships different physical and biochemical covariates such as temperature, particle size, composition and oxygen concentration~\citep{Cram_2018}. Many of these models rely on a simplification in which marine snowflakes are split into two representative categories: large, fast sinkers, and small floaters~\citep{Burd_2009,Devries_2017}.
The phenomenological nature of these models, and, in particular their reliance on sediment trap data in determining some of their free parameters, makes them difficult to validate directly using experimental observations.
Despite the calls for better validation using experimental data~\citep{Boyd_2007}, few publications attempt depth-dependent comparisons between in-silico and experimental observations, and even fewer go beyond goodness-of-fit metrics.
Another window into the discordant theoretical modelling approaches are the cross-model differences which, even at a fixed depth and with global averaging, are as large as 200\% in case of the state-of-the art global carbon cycle models~\citep{Burd_2024}. These differences persist despite the calibration of these models against common biogeochemical data.

\begin{figure*}
    \centering
    \includegraphics[width=0.95\linewidth]{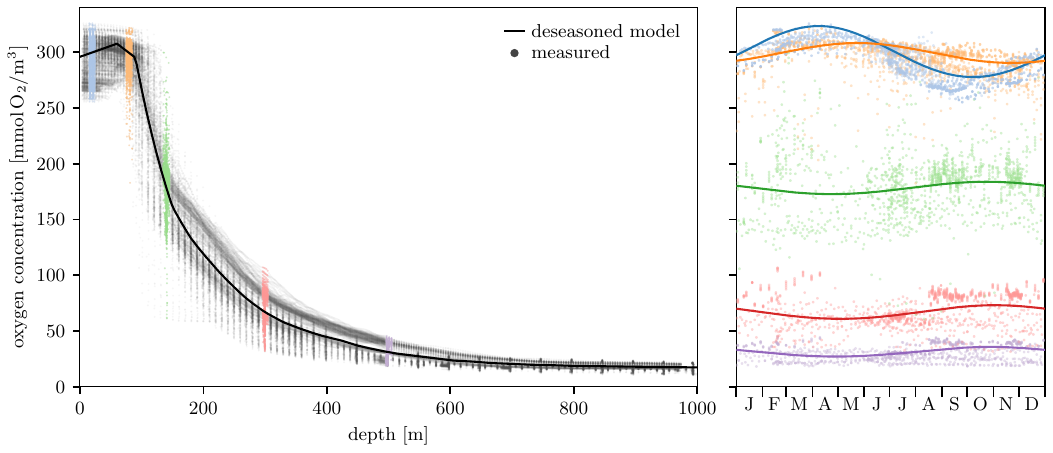}
    \caption{
    \textbf{Comparison of measured and modelled oxygen concentration.} Left: depth-dependent oxygen concentration. All  measurements used (points) are compared with the model-derived deseasoned mean (solid line). Coloured bands at a given depth correspond to the right panel. Right: impact of season on oxygen concentration at selected, 5 m wide depth bands of 20 m, 80 m, 140 m, 300 m, and 500 m, together with fitted seasonal variation (solid line).}
    \label{fig:oxygen_vs_depth}
\end{figure*}

To summarise, despite the seeming abundance of measurements, they remain scattered both geographically and temporally. In the context of Thorium-based measurements,~\citet{Ceballos_2022} state that ``very few studies reported simultaneous sampling of complementary non-thorium measurements, such as sediment traps [...] a total of six studies''. Thorium-to-sediment-trap comparisons in regions of high marine snow intensity show a large disagreement between methods with 4x to 16x values obtained using the isotope imbalance method \citep{Lalande_2008}.

There is, therefore, a strong need for alternative measurement methods which do not rely on sediment traps and can be treated as truly independent (if indirect) measurements of the POC flux. 

In this work, we develop a new method of measuring the Martin curve that utilises the intertwining relation between oxygen and carbon budgets. We begin by considering the dynamics of those elements and derive from them, under appropriate simplifications, the final formula for the carbon flux. Should the presented method be accepted by the community as a possible reference, it would allow for comparisons where other measurements are not currently available, or serve as a guide or reference point for alternative methods.

The proposed technique starts with the autonomous measurements of the depth-dependent oxygen concentration from the ARGO-BGC programme supplemented by earlier estimates of diapycnal diffusivity profiles and elemental composition of POC matter.
Our method computes deseasoned, depth-dependent oxygen concentration profiles. These are then used to estimate vertical diffusive oxygen transport, which can be used to calculate $\POCf$.

We demonstrate the usefulness of the proposed method by comparing our measurements at ocean station PAPA ($50.1^\circ\textrm{N}$ $144.9^\circ\textrm{W}$)--a station with the longest and high-quality time series of measurements.
In the vicinity of this station, multiple carbon flux measurements were undertaken with both types of sediment traps and with thorium-based methods, allowing for thorough validation of our method.
This station is located at a high latitude of $50^{\circ}\,\text{N}$ where $\POCf$ is relatively large (of the order of $1 \,\mathrm{mmol / m^2 day}$, compared to, for example $0.1\, \mathrm{mmol / m^2 day}$ at $16^{\circ},\text{N}$~\citep{Cram_2022}).
Station PAPA is among the most-studied open-ocean sites in the world~\citep{Siegel_2021} and can be thought of as a ``model organism'' of biogeochemical investigations.
Additionally, the location of the station is characterised by strong vertical and weak horizontal gradients (ibid.), making it ideally suited for the application of the proposed method.

We present results for two related quantities: $\POCf$ and transfer efficiency ($\TE$), defined as $\TE(z) = \POCf(z) / \POCf(z=100\mathrm{m})$. 
First, the comparison of different methods in terms of $\POCf$ allows for the estimation of absolute errors in the downward carbon flux and can be used as a diagnostic for measurement precision.
Second, the comparison in terms of $\TE$ focusses more on the shape of the flux attenuation curve.
This shape informs the penetration depth parameter used widely in global carbon cycling models.~\citep{Kwon_2009,Long_2021}
Additionally, in our method, the estimated $\TE$ is more robust to the choice of parameters describing diapycnal diffusion and POC's elemental composition.

\section{Experimental data}

In the following sections, we describe the primary data used for the analysis: the preprocessing of time-, position-, and depth-dependent measurements of oxygen concentration $\OXYc(z)$ and the historical measurements of the diapycnal diffusivity $\kappa(z)$. 
Additionally, we outline the validation data consisting of historical estimates of $\POCf$.

\subsection{Oxygen concentrations}

For oxygen concentration data, we chose the ARGO dataset, which provides excellent global coverage both on the ocean surface and at depth. Raw data were downloaded using the OneArgoPy utility~\citep{Stephenson_2025,Stephenson_2025_github}, and they were processed by dropping values with set quality control flags. Pressure was transformed to depth data by multiplying by the average seawater density ($\rho = 1027\; \mathrm{g/m^2}$). Oxygen concentrations from the measurements within $100\;\textrm{km}$ from station PAPA
($N = 61\,927$) were used for the estimation of the mean value of oxygen concentration as a function of depth. The spatial and temporal distribution is shown in Fig.~\ref{fig:argo_sources}. The time- and space-resolved concentrations were fitted using a least squares method.
The logarithm of the values of measured oxygen concentrations was used as a dependent variable in the fit, 
allowing for a piecewise linear variation of the concentration with depth, with nodes every 30 m and a piecewise linear, depth dependent, sinusoidal seasonality.
Additionally, we included a fixed effect term for the float id and a linear term for easting and northing. The fitting procedure is described in greater detail in the Appendix. 
The raw data and the deseasoned concentration are shown in Fig.~\ref{fig:oxygen_vs_depth}, which also demonstrated the modelled seasonality.
The average values of ARGO float data were compared with the measurements taken during the independent EXPORTS campaign at the same site~\citep{Siegel_2021}. It shows satisfactory agreement (see Appendix), but because of weaker coverage and a smaller number of observations, EXPORTS data are noisier. The agreement with independent results supports the presented averaging procedure.

\subsection{Diapycnal diffusivity}

The applicability of the oxygen method hinges on a correct estimation of the diapycnal eddy diffusivity. Several estimation strategies have been employed in the past, either from tracking or from mixing microstructure measurements.

A variety of tracers have been used: anthropogenic atmospheric pollutants (such as radioisotopes from nuclear tests~\citep{Jenkins_1980}) as well as tracers deliberately injected at or below the water surface~\citep{Ledwell_1993}. The concentrations of the tracers were then measured over a period of time to study their diffusion in the water column, from which the apparent vertical diffusion coefficient can be inferred.

Microstructure-based methods use a range of theoretical and phenomenological relationships between the diapycnal diffusivity and either the Cox number or dissipation rate and buoyancy frequency. High-spatial-resolution measurements of velocity and temperature fields (among others) can be analysed using these methods to obtain the diffusivity estimates~\citep{Osborn_1980,Gargett_1984}.

Following the description of~\citet{Pelland_2017}, we assumed a simple functional depencence of the eddy diffusivity on depth $z$, given by
\begin{equation}
    \kappa(z) = K_\mathrm{deep} + K_\mathrm{surface} \exp(-z/K_{\mathrm{length}}),
\end{equation}
which accounts for a smooth, rapid decline in the surface ocean, followed by a stable value in the deep ocean.

The estimation of parameters used in this approximation is a difficult task, with $K_\mathrm{deep}$ studied extensively in the literature \citep{White_1981,Toole_1994,Polzin_1997,Ledwell_1998,Rehmann_2000,Waterhouse_2014,Banyte_2012,Kunze_2017,Pelland_2017,Du_2025}. 
Thanks to an extensive compilation of global measurements of quiescent eddy diffusivity by microstructure profiles and indirect measurements of mixing presented in~\citet{Waterhouse_2014} we can estimate a value of $K_\mathrm{deep}$. 
Specifically, selecting values at a depth of 500 m, we get $K_\mathrm{deep}=(1.1\pm0.3)\times10^{-5}\;\textrm{m}^2/\textrm{s}$ (for data analysis see Appendix).

For the value near the surface, indirect measurements of mixing by studying the balance of salinity and potential temperature were obtained by~\citet{Pelland_2017}, and are used here as a primary source (see also \citep{Ledwell_1998,Rehmann_2000,Pelland_2017,Nan_2022}). The surface value was estimated to be $K_\mathrm{surface}=(8.5\pm0.4)\times10^{-4}\;\textrm{m}^2/\textrm{s}$, with the attenuation lengthscale of $K_{\textrm{length}}=4.4\; \textrm{m}$ (see Appendix).

\subsection{Validation data: carbon flux measurements}

To validate our predictions, available measurements of $\POCf(z)$ for ocean station PAPA were gathered. Most of the results were sourced from an earlier global elaboration of $\POCf$ measurements~\citep{Mouw_2016} by selecting results within $100\;\textrm{km}$ from the station. This database was expanded with the results from~\citet{Wong_1999,Wong_2002,Mackinson_2015,Buesseler_2020_b,Estapa_2021,Tian_2025}, all within the selected range of $100\;\textrm{km}$. This provided a total of $N=1\,316$ data points distributed over depth. For the ease of presentation, the validation data were grouped over author-period bins with three time periods: 1980--2000, 2000--2010, and 2010--2020, and into depth bins of $120\;\textrm{m}$ size.
Transfer efficiency was computed for a given time period by first averaging over all measurements (of all authors) in a given depth bin and then dividing by the $100\mathrm{m}$ bin. This provided enough data points to estimate $\TE(z)$ with reasonable uncertainty. Whenever possible, the standard error of the mean (estimated from multiple measurements) is presented as uncertainty.

\section{Methods}

\begin{figure}[t]
    \centering
    \includegraphics[width=0.7\linewidth]{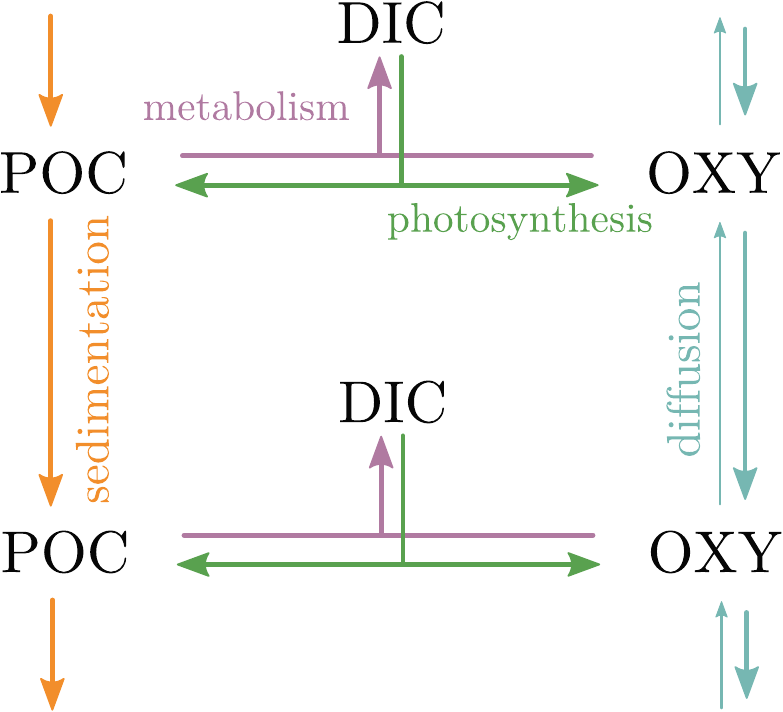}    
    \caption{\textbf{Fluxes in the carbon-oxygen system.} Pictorial representation of the fluxes of POC streams (blue) and oxygen streams (orange) shown. Downward POC stream is controlled by the sedimentation process while oxygen vertical transport is controlled by eddy diffusion (vertical arrows). Interconversion of oxygen and dissolved \CDIOX{} into POC through photosynthesis, and in reciprocal direction through respiration leads to coupled source-sink terms in the equations governing carbon and oxygen budgets allowing for estimation of one from the other.
    }
    \label{fig:graphical_abstract}
\end{figure}

\subsection{The Carbon--Oxygen system}

\begin{figure*}
    \centering
    \includegraphics[width=0.95\linewidth]{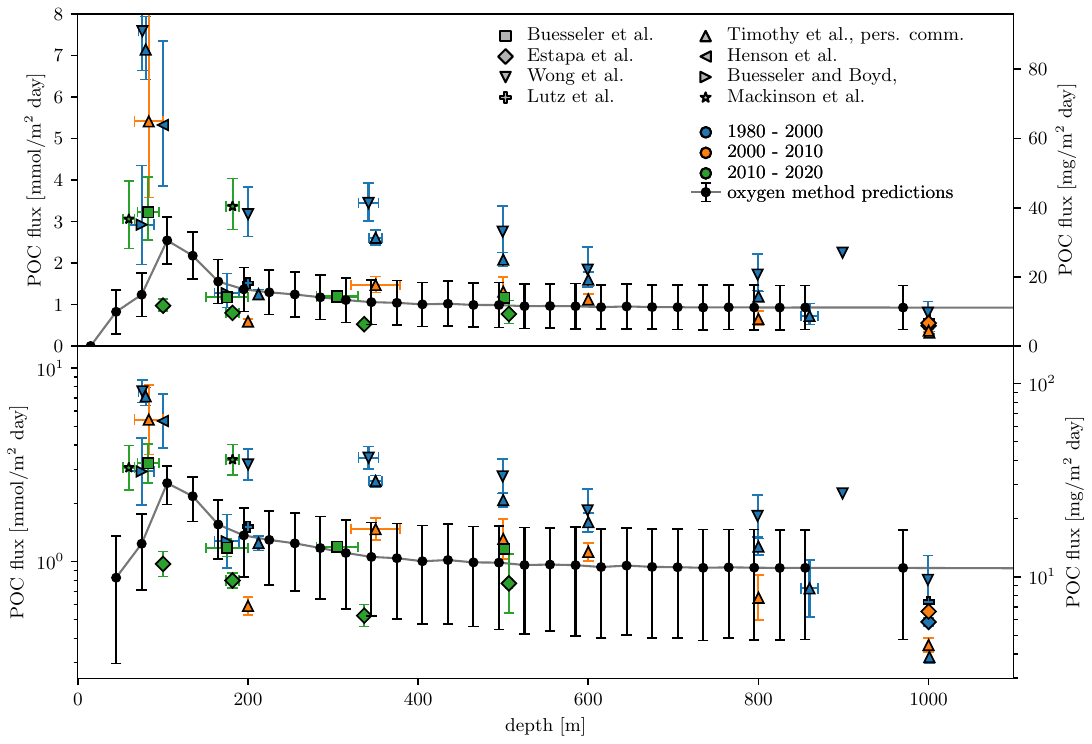}
    \caption{Comparison between the oxygen method and aggregated data at ocean station PAPA.  Both panels represent the same values, the bottom one is on logarithmic scale as recent work of~\citep{Taylor_2026} suggested to be a better way to describe the carbon flux. Oxygen method aligns very well with recent measurements, while older measurements are systematically above computed flux. Nonetheless, overall described new method aligns well with experimental results obtained in well established and popular methods using either sediment traps or thorium \citep{Wong_1999,Wong_2002,Buesseler_2009,Henson_2011,Timothy_2013,Mackinson_2015,Buesseler_2020_b,Estapa_2021}. }
    \label{fig:pocf_oxygen_vs_sediment}
\end{figure*}
\begin{figure*}
    \centering
    \includegraphics[width=0.95\linewidth]{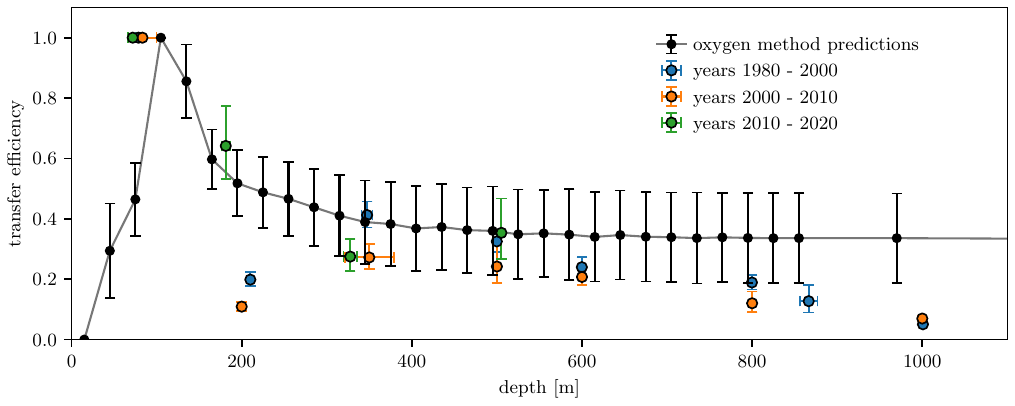}
    \caption{The transfer efficiency derived by the oxygen method compared with experimental results. Data is aggregated over year periods and depth bins of 133 m, and normalised to compute the transfer efficiency by the top value. The oxygen data was normalised to the value just below $100\;\textrm{m}$.}
    \label{fig:transfer_efficiency}
\end{figure*}

Our method of estimation of $\POCf$ uses the following observations. 
First, oxygen concentrations are relatively easy to measure and we can use them to estimate oxygen fluxes. 
Second, the primary vertical transport mechanism of dissolved oxygen is diapycnal mixing. Diffusive fluxes of oxygen can be computed from oxygen gradients with the proportionality constant being the diapycnal diffusion coefficient (which was measured with various methods in the past).
Third, carbon and oxygen budgets are inherently coupled through the processes of photosynthesis and respiration (which themselves form a reciprocal pair) as depicted schematically in Fig.~\ref{fig:graphical_abstract}.
Fourth, $\POCf$ at the ocean surface is known to be zero (no particles exit or fall onto the ocean surface); This information can be used as a boundary condition in the balance equation.

We express the idea above using the budget equations where fluxes and sources are expressed in molar terms. 
Molar carbon content $\POCc$ of a fluid parcel at a given depth $z$ can change over time $t$ through two mechanisms: vertical imbalance of the in- and out- flowing $\POCf$ and directly by creation/destruction (respiration/photosynthesis) processes $s_{\textrm{POC}}$. The situation is analogous for the oxygen budget.
Assuming negligible contributions from the disequilibrium of isopycnal transport (appropriate at moderate depths) the budget equations take form
\begin{eqnarray}
\der{t}\POCc & = & - \der{z} \POCf + s_{\textrm{POC}}, \label{eqn:carbon_balance}\\
\der{t}\OXYc & = & - \der{z} \OXYf + s_{\textrm{OXY}}.\label{eqn:oxygen_balance}
\end{eqnarray}

Now taking a yearly average of Eqs.~\eqref{eqn:carbon_balance} and~\eqref{eqn:oxygen_balance} results in 
\begin{eqnarray}
0 & = & -\der{z} \POCf +  s_{\textrm{POC}}, \label{eqn:stat_carbon_balance}\\
0 & = & -\der{z} \OXYf + s_{\textrm{OXY}},\label{eqn:stat_oxygen_balance}
\end{eqnarray}
with the time derivative dropping out under the assumption of periodic variation of concentrations. Alternatively, the equations above can be derived by neglecting the time derivatives directly, but this is a stronger condition. 

The main driver of vertical oxygen transport is the eddy diffusion with a depth-dependent diapycnal diffusion coefficient $\kappa(z)$. The expression for the flux, in the case of a locally linear relationship is \citep{van_Kampen_1992}
\begin{eqnarray}
    -\OXYf & = & \kappa \frac{\pd}{\pd z}\OXYc,\label{eqn:fick_oxygen}
\end{eqnarray}
with a position-dependent diffusion coefficient $\kappa$.

A simplified biochemistry of the carbon-oxygen system can be expressed by relating the source terms of the oxygen and the carbon equations 
\begin{eqnarray}
    s_{\mathrm{OXY}} & = & \alpha\;s_{\mathrm{POC}},\label{eqn:poc_stoichiometry}
\end{eqnarray}
with $\alpha$ controlling stoichiometry of the photosynthesis/respiration pathway. A na\"{\i}ve photosynthesis equation (\ce{CO2 + H2O -> CH2O + O2}) suggests $\alpha = 1$ when $\OXYc$ is measured in moles of \ce{O2} and $\POCc$ in moles of \ce{C}. A more realistic model is obtained by taking $\alpha = 1.45$ based on analysis of oceanic organic mater composition~\citep{Redfield_1963, Richards_1965, Takahashi_1985,Anderson_1994, Shaffer_1999, Hedges_2002}, called the Redfield-Ketchum-Richards stoichiometric equation.

Inserting Eqs.~\eqref{eqn:fick_oxygen} and~\eqref{eqn:poc_stoichiometry} into the budget equations we obtain
\begin{eqnarray}
0 & = & - \der{z} \POCf +  \alpha\;s_{\textrm{OXY}}, \label{eqn:stat_carbon_balance}\\
0 & = & \der{z} \kappa \der{z}\OXYc + s_{\textrm{OXY}} , \label{eqn:stat_oxygen_balance}
\end{eqnarray}
which can be rearranged into a differential equation for $\POCf$
\begin{equation}
    \der{z} \POCf =-\frac{1}{\alpha}\der{z} \kappa \der{z}\OXYc.
\end{equation}

By integration, we obtain an expression for the carbon flux as a function of depth with the depth-dependent diffusion coefficient and oxygen concentration
\begin{equation}
        \POCf(z) =\frac{1}{\alpha}\left(-\kappa(z)\der{z}\OXYc(z)\right) + \mathrm{const}.
    \label{eqn:integration}
\end{equation}

Finally, we apply the ``no flux at the surface'' boundary condition, $\POCf(z=0) = 0$, to arrive at
\begin{equation}
    \begin{split}
        &\POCf(z) = \frac{1}{\alpha}\left(\kappa(z = 0)\der{z}\OXYc(z = 0) - \kappa(z)\der{z}\OXYc(z)\right).
    \end{split}
    \label{eqn:flux_final}
\end{equation}

It is worth noting that the expression for $\POCf$ scales linearly with $\kappa$, that is, doubling $\kappa$ results in the doubling of $\POCf$, provided that the depth-dependence of $\kappa$ is kept fixed. This reduces the sensitivity of transfer efficiency $\TE$ to the choice of parameters. Recalling the definition
\begin{equation}
    \TE(z) = \frac{\POCf(z)}{ \POCf(z=100\mathrm{m})},
    \label{eqn:te_def}
\end{equation}
one gets a quantity which is robust to the rescaling of $\kappa$ and completely independent of the value of $\alpha$, provided that $\alpha$ is depth-independent.

An alternative approach would be to fix the integration constant by the measurement of $\POCf$ at a known depth. This reduces the sensitivity of the presented method to the estimation of the gradients close to the ocean surface at the price of breaking the desirable $\kappa$-scaling robustness of the $\TE$ expression.

\begin{figure*}
    \centering
    \includegraphics[width=0.95\linewidth]{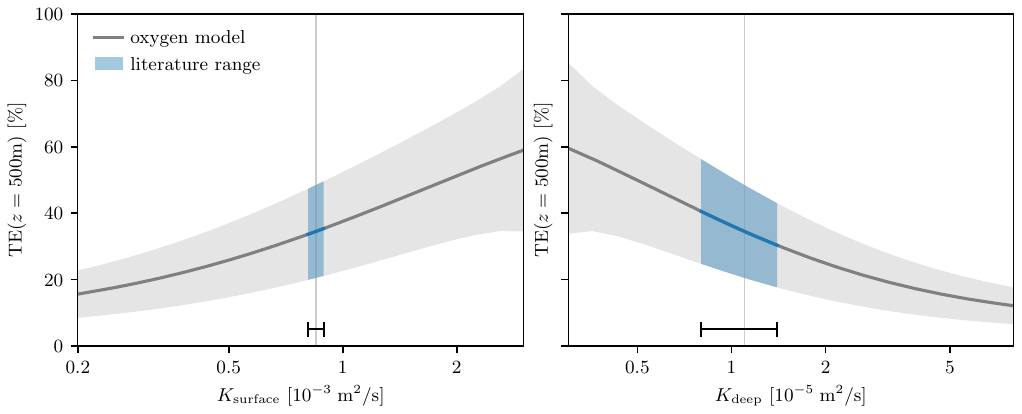}
    \caption{Sensitivity analysis to two model parameters: deep limit of diapycnal diffusivity $K_{\mathrm{deep}}$ and shallow limit of diapycnal diffusivity $K_{\mathrm{deep}}$ despite order of magnitude changes to the parameters the changes in transfer efficiency are relatively modest with differences smaller than experimental uncertainty arising from oxygen concentration measurements. In case of $K_{\mathrm{deep}}$ this is a result of concordant impact on estimates at different depths, much of which cancels out due to division by the bottom of euphotic zone estimate.}
    \label{fig:vary_eddy}
\end{figure*}

\subsection{Estimation from experimental data}

Our method allows for the estimation of the depth-dependent oxygen gradients explicitly. By choosing a differentiable basis of functions for the depth dependence, the gradients of the log-concentration of oxygen are simply computed as weighted fit coefficients (see Appendix for details). From the gradients of the log-concentration, the true gradients are obtained by linear propagation rules.
Because of the method of estimation these values are obtained with a correlated error covariance.

Because the $\POCf$ computation procedure requires subtracting surface fluxes at all depths, it introduces additional correlation structure, which is further complicated in the normalisation of $\TE$. To address this issue, we compute the estimation uncertainties by a bootstrap procedure over the float WMO identification number (float id). This procedure also captures possible error correlation within one profile and across profiles obtained with the same measurement device.

\section{Results}

The predicted mean $\POCf$ based on oxygen concentration is shown as a function of depth in Fig.~\ref{fig:pocf_oxygen_vs_sediment} without any fitting. The only model parameters, $\kappa(z)$ and $\alpha$, were determined in independent research and taken from earlier publications.

In the presented approach, the model explicitly imposes a zero carbon flux at the surface, since no POC can be generated above the water column. Going deeper, we observe the maximum downward flux of POC at the bottom of the euphotic zone (around $z = 100\mathrm{m}$), where all net productivity is accumulated and where particulates have not yet been remineralised. The depth at which the euphotic zone ends was not fitted or fixed otherwise, but comes out of the measurement procedure naturally.

The maximum, yearly averaged $\POCf$ at Ocean Station PAPA according to our method is $\POCf(z=105\;\mathrm{m}) = 2.5\pm 0.6\;\mathrm{mmol C / m^2 day}$, a satisfactory agreement with earlier measurements considering the extreme scatter of prior observations. There, cross-observation differences are as much as 200\% and can be as large as 300\%.

Furthermore, we observe a plateau of $\POCf$ at a greater depth with $\POCf(z > 500\;\mathrm{m})$ estimated to be $0.9\pm 0.5\;\mathrm{mmol C / m^2 day}$ also in satisfactory agreement with earlier measurement data.

For the sake of comparison with literature data, our results for $\POCf$ against depth are presented in Fig.~\ref{fig:pocf_oxygen_vs_sediment} together with earlier measurements, plotted as grouped bi-decade averages (marked by colours) with standard errors of the mean indicated within each group. The smallest deviations are seen from the most recent measurements (green symbols in Fig.~\ref{fig:pocf_oxygen_vs_sediment}). 
The main discrepancy is concentrated in shallow waters which are especially difficult to measure with traps due to the flow around trap problem.

Our results also show that great care needs to be taken to control the submersion depth of floats close to the edge of the euphotic zone with a 50\% change in $\POCf$ concentrated within 50 m below the bottom of the euphotic zone.

Following the peak of the carbon flux, a clear decay typical for the Martin curve is visible, which slows down at greater depths. To compare the character of this decay with earlier works, we adopt the typical description for the shape of the flux attenuation curve
\begin{equation}    \POCf\approx\mathcal{F}_e\left(\frac{z}{z_e}\right)^{-b},
\end{equation}
where $\mathcal{F}_e$ is the flux and $z_e$ is depth at a certain point, here taken to be just below the euphotic zone.
We note here that models of the Martin curve are based on functions that converge to zero in the deep ocean, and we use the equation above despite the plateau seen in the oxygen method. 
Fitting the proposed functional form to data for $z < 500 \;\textrm{m}$ gives the Martin exponent of $b=0.82\pm0.03$, which is consistent with values reported in the literature~\citep{Martin_1987,Francois_2002, Buesseler_2009}.

We also used our method to calculate the transfer efficiency, Eq.~\eqref{eqn:te_def}, and compare it with standard measurement methods in Fig.~\ref{fig:transfer_efficiency}. The oxygen method is in very good agreement with the measurements from the 2010-2020 timespan, while older ones tend to deviate for deeper waters. This is probably caused by the increasing importance of anoxic respiration at depth, which cannot be detected by the oxygen concentration analysis, or by an increase in the importance of the neglected horizontal transport of oxygen.

\section{Discussion}

\subsection{Parameter sensitivity}
\label{sec:parameter_sensitivity}

Our method of measurement depends on physical constants determined previously in literature, namely the deep ocean eddy diffusivity, $K_\textrm{deep}$, surface eddy diffusivity $K_\textrm{surface}$, diapycnal diffusion attenuation length $K_\textrm{length}$ and the Redfield coefficient $\alpha$.

By construction, $\TE$ estimated using our method is completely independent of the choice of $\alpha$ and $\POCf$ simply scales linearly with $\alpha$, thus a particular value of $\alpha$ has a limited impact on the conclusions drawn from this estimation. Similarly, $\TE$ does not change when $\kappa$ is rescaled. The shape of the $\kappa(z)$ curve, however, has an impact on the $\TE$ estimates.

To quantify the sensitivity of our analysis to the literature values of reported diapycnal diffusivity coefficients, in Fig.~\ref{fig:vary_eddy}, we present changes of TE upon varying the input values of $K_\textrm{deep}$ and $K_\textrm{surface}$. 
As shown in the figure, changing these values within the literature range, marked in blue, changes the estimates of $\TE$ only slightly, especially compared to the uncertainty arising from oxygen concentration estimates. Viewed from another angle, as long as the order of magnitude of $K_\textrm{deep}$ and $K_\textrm{surface}$ are known correctly, the leading source of uncertainty is the oxygen concentration measurement.

In the past, similar measurements (albeit with geographical dependence included) were used in a reciprocal estimation, where diapycnal diffusivities were estimated from oxygen fluxes, rather than the other way round~\citep{Fiadeiro_1978}. Our sensitivity analysis shows that running our model backwards to estimate diffusivities (using the sediment trap measurements to anchor $\TE$) would constrain those only very weakly.

\subsection{Limits of applicability}

There are two major simplifications in the technique presented: first, the oxygen-carbon system is modelled in a simplistic way; second, the system is assumed to be effectively one dimensional.

\subsubsection{Carbon-oxygen coupling}

While a particular value of the conversion factor $\alpha$ between oxygen and POC sources is of relatively little importance, the present analysis hinges on the stoichiometry being independent of depth.
This can be examined in more detail by estimating carbon and oxygen fluxes that are not part of the photosynthesis-respiration pathway. It has been studied extensively, with the work of \citet{Hedges_2002} determining an average elemental formula for plankton biomass and determining how much of \ce{O2} is required to oxidise it. Their results yield the ratio of full oxidation/creation of an average compound requires a ratio of 1 mole of \ce{C} to around 1.45 moles of \ce{O2}. \citet{Kortzinger_2001} examined the \ce{-O2} : \ce{C} ratios in greater detail and showed that it depends on the depth very weakly, with about 10\% difference per a kilometer of depth). We therefore argue that violation of the assumption of depth-independent value of $\alpha$ are of secondary importance to the precision of our method.

\subsubsection{Single column model}

The second simplification underpinning our model is the exclusion of the isopycnal advection terms from Eqs~\eqref{eqn:carbon_balance}-\eqref{eqn:oxygen_balance}. While this assumption seems to be strong, here we analyse it in detail. To deem the advective terms negligible in the advection-diffusion equation for the concentration of solute, one requires the divergence of the isopycnal oxygen/POC current to be small, that is
\begin{equation}
    \nabla \cdot (\mathbf{u} c) \simeq 0,
\end{equation}
where $c$ is the concentration of solute, and $\mathbf{u}$ is the local velocity field. Expanding the divergence, we obtain
\begin{equation}
    \mathbf{u} \cdot \nabla c +  c \; (\nabla \cdot \mathbf{u}) \simeq 0.
\end{equation}
The second term vanishes in locations with negligible upwelling. We thus conclude that for the isopycnal advection to play a significant role, cooperation between concentration gradients and the mean isopycnal velocity field is required. The estimation of these gradients and velocities is feasible with the measurements from the ARGO profilers, and we hope to address it in future work.

\subsection{Method validation}

We see validation of our method against existing sediment trap data as a step towards consensus on the values of the $\POCf$ at the most studied ocean station. In particular, all of the measurements used as a comparison are ultimately dependent on POC samples collected during respective measurement campaigns, whether through the \ce{C}:\Thiso{} ratios or directly in the case of sediment traps. Our method, on the other hand, can be treated as a truly independent measurement, provided appropriate conditions are present at the study location.

Further work is required to address known omitted variables from the comparison. It is known, for example, that $\POCf$ displays pronounced seasonality; simultaneously, measurements are performed preferentially in some months (cf. \citet{Ceballos_2022} for such an analysis of \Thiso{} measurements). If this is the case, then a simple average of the measured $\POCf$ is a biased estimator of the yearly average $\POCf$. An analogous complication arises from the coordination of measurements with bloom periods. In that regard, measurements based on autonomous floats are less susceptible to temporal biases (cf. right panel of Fig.~\ref{fig:oxygen_vs_depth}) and might provide better estimates than direct, historical measurements.

Recognised biases with well-established underlying mechanisms can subsequently be accounted for using appropriate statistical techniques. This differs from empirical corrections aimed at reconciling discrepancies between methods, for example through scaling factors, without explicitly accounting for their underlying causes. As discussed above, such discrepancies may arise from benign confounding effects, and applying empirical corrections at an early stage may complicate subsequent analyses aimed at identifying and accounting for these effects.

\section{Conclusions}

In this work, we have developed a new method for estimating the depth-dependent POC flux (the Martin curve) and computing the transfer efficiency based only on the autonomous measurements of the oxygen concentration. 
The method, in the simple form presented above, is appropriate for sites with a well-developed, monotonic oxygen gradients.
A particular strength of this method is the relative ease of oxygen concentration measurements and the availability of large datasets, most notably from the ARGO BGC programme. 
Physical insight and minimalist modelling of the carbon-oxygen system underpin the presented procedure, which allows for an explicit examination of all of its assumptions.
The modular nature of the physical laws constituting the model allows future work to build on our observations with more nuanced models of transport, biochemistry, or additional experimental data sources.
By keeping the modelling simplistic, we were able to obtain POC flux estimates with precision rivalling the contemporary direct methods of measurement, especially at moderate depths ($z<600\;\textrm{m}$).
We emphasise that no parameter was fitted to make the comparison with existing methods favourable -- all of the model constants are transparently derived from the existing literature and have only a modest impact on the model outcomes (when varied within the literature-reported values).
This is in contrast with other indirect methods of measurement, in which calibration constants are required on a per-location basis.
The expanding BGC-Argo programme offers promising opportunities for further model development and refinement as more data become available and observational coverage improves (cf. Fig.~\ref{fig:argo_sources}).

In this light, physics-informed approaches such as the presented method offer an attractive alternative to purely phenomenological ones, by naturally yielding mechanistic understanding without sacrificing predictive power.

\codedataavailability{Reproduction code and data are available on GitHub \url{https://github.com/turczyneq/oxygen-to-martin/}. Raw oxygen concentration data can be obtained from the ARGO project directly using the scripts included in the code release.}

\authorcontribution{
\textbf{Conceptualization}: RW (lead), JT and ML (supporting)
\textbf{Data curation}: RW and JT (lead)
\textbf{Formal analysis}: RW and JT (lead)
\textbf{Funding acquisition}: ML (lead)
\textbf{Investigation}: RW and JT (lead), ML (supporting)
\textbf{Methodology}: RW (lead), ML and JT (supporting)
\textbf{Project administration}: RW and ML (equal), JT (supporting)
\textbf{Software}: RW and JT (lead)
\textbf{Supervision}: RW (lead), ML (equal), JT (supporting)
\textbf{Validation}:  RW and JT (lead), ML (supporting)
\textbf{Visualization}: RW and JT (lead), ML (supporting)
\textbf{Writing -- original draft}: RW and JT (lead)
\textbf{Writing -- review \& editing}:  RW, JT and ML (equal)
}
\competinginterests{Authors declare no competing interests}
\renewcommand{\acknowledgementsname}{AI and LLM use statement}
\begin{acknowledgements}
This  manuscript  was  prepared without the use of LLMs and AI tools. 
LLMs were used for small code blocks generation in some of the data cleaning and processing scripts.
\end{acknowledgements}
\renewcommand{\acknowledgementsname}{Acknowledgements}
\begin{acknowledgements}
We are grateful to Jonasz Słomka, Karol Kuliński and Emilia Trudnowska for discussions. The work of RW was supported by Humboldt Research Fellowship for postdocs by the Humboldt Foundation. 
JT is grateful for funding from a Polish National Agency for Academic Exchange grant no. BPN/PPO/2024/1/00008.
ML acknowledges the support of IDUB programme of the University of Warsaw.
\end{acknowledgements}

\bibliographystyle{copernicus}
\bibliography{references}

\clearpage

\begin{appendix}
\section{Oxygen concentration modelling}

The quality of the estimates of $\POCf$ in the presented method hinges on the precise estimates of oxygen concentration profile, and a reliable method of estimation of vertical oxygen gradients.
The fact that oxygen concentration varies by several orders of magnitude in the depth range under consideration further complicates the estimation procedure. We postulate that the assumption of approximately constant relative error in oxygen concentration measurement provides a modelling framework better suited for the experimental data than assuming a constant absolute error.
Models with multiplicative noise can be transformed into models with additive noise by simply taking a logarithm of the dependent variable. The resulting additive noise models can be then estimated using standard linear estimators (in our case OLS).

We model oxygen log-concentration as a piecewise linear, continuous function of depth with a seasonal variation which is sinusoidal in time, with a depth-dependent phase shift and amplitude.
This estimation target can be expressed as a linear problem by expressing the dependent variable as a linear combination of functions $f_s(z) = \max(0,z-s)$ for a fixed selection of nodal points $s \in S$. The seasonal component can also be included as a linear combination of $\sin(2\pi t)$ and $\cos(2\pi t)$ where $t$ is time of year.
Additionally, we allow for float fixed effects -- these remove float-dependent multiplicative biases (arising from a miscalibration of sensors) by incorporating constant a term, possibly different for each float.

Finally, we arrive at the following estimation problem for $\log(\OXYc)_i$ with $t_i$ being time of year of $i$-th measurement, $z_i$ the depth at which this measurement was taken, and $v_i$ the identification number of the float that took said measurement

\begin{equation}
\begin{split}
\log(\OXYc)_i = \\
  &\phantom{+\,\,} \sum_{s \in S} \beta_s f_s(z_i) \\
  &+ \sum_{s \in S} \gamma_s f_s(z_i) \sin(2\pi t_i) \\
  &+ \sum_{s \in S} \delta_s f_s(z_i) \cos(2\pi t_i) \\
  &+ \sum_{v \in V} \phi_v \mathbb{1}(v = v_i) \\
  &+ \epsilon_i
\end{split}
\end{equation}
with $\beta_s$, $\gamma_s$, $\delta_s$, $\phi_v$ being the estimated parameters and $\epsilon_i$ denoting the error term.

Thanks to piecewise linear depth dependence, the computation of yearly average oxygen log-concentration gradient $u_{\log}$ at a given depth is particularly easy: the contribution of  time-dependent terms is zero on average, and we are left with
\begin{equation}
    u_{\log}(z) = \sum_{s \in S} \beta_s \mathbb{1}(z > s)
\end{equation}

From this, we can estimate yearly average oxygen concentration gradient $u$ at a given depth using yearly average oxygen-log concentration $\langle\log(\OXYc)(z)\rangle$ as
\begin{equation}
    u(z) = \exp(\langle\log(\OXYc)(z)\rangle) u_{\log}(z).\label{eqn:gradient_estimation_final}
\end{equation}

Uncertainty of the estimate \eqref{eqn:gradient_estimation_final} was computed using the bootstrap method. The estimation procedure was repeated multiple times with random subsets of experimental data. They were prepared by splitting the original sample into disjoint batches labelled by float id and selecting random subset of these batches as input to the estimation procedure.

\begin{figure}
    \centering
    \includegraphics[width=0.95\linewidth]{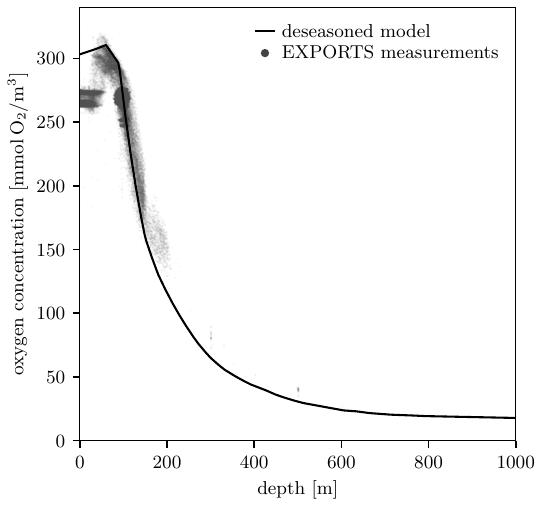}
    \caption{Comparison of ARGO based average to independent measurements from the EXPORTS cruise, encompassing 3 surveys. The Winkler survey began on 14 August and finished on 9 September, while Aandera and Seabird finished on 1 December.}
    \label{fig:oxygen_compare}
\end{figure}

\section{Comparison with EXPORTS oxygen data}
\begin{figure}
    \centering
    \includegraphics[width=0.95\linewidth]{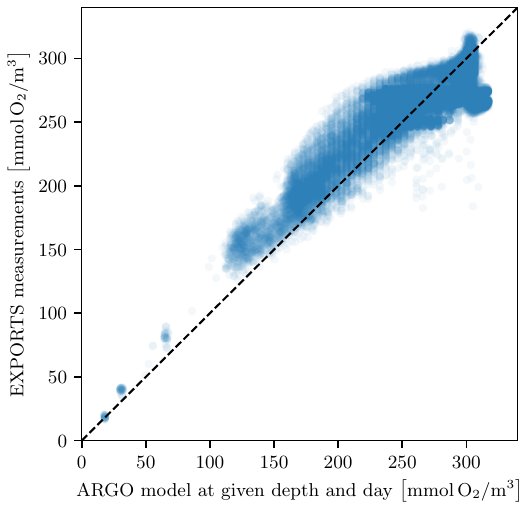}
    \caption{Comparison of ARGO based average with included time dependence with respect to Exports campaign results. The predicted oxygen concentration was computed from the model for a given depth and day of the year for a point from the Exports measurements.}
    \label{fig:oxygen_teo_vs_exp}
\end{figure}

In order to validate the average oxygen concentration computed from ARGO data, we have compared it to independent measurements taken during the EXPORTS-NP cruise~\citep{Siegel_2021}. Comparison with those independent results are shown in Fig.~\ref{fig:oxygen_compare}, demonstrating good agreement, especially with measurement from the Winkler probe in deeper waters. Here, it is important to recall that EXPORTS measurements were taken at a certain time of the year. A comparison between ARGO-modelled oxygen concentration and the independent measurements with included time dependence are shown in Fig.~\ref{fig:oxygen_teo_vs_exp}. The ARGO oxygen concentration was computed from the float data for a given day of the year and a depth corresponding to the results from Winkler, Aandera and Seabird surveys.

\section{Parameters of diapycnal diffusion model} 
To determine the value of surface eddy diffusivity $K_\textrm{surface}$ we have used the results of~\citet{Pelland_2017}. In their work they have computed estimates of surface eddy diffusivity based on dynamics of heat and salinity from June 2008 to January 2010 with monthly bins. Their results are given with uncertainty under \texttt{data/eddy\_diffusion/pelland\_2017.csv} in the attached repository. Since from their results it is clear that appropriate scale for analysis of eddy diffusion is logarithmic one, an average is done on logarithm of values and then transformation recovers exponentiated value $K_\mathrm{surface}=(8.5\pm0.4)\times10^{-4}\;\textrm{m}^2/\textrm{s}$.

Similarly, the value of $K_\textrm{deep}$ was taken from compilation of global measurements of quiescent eddy diffusivity presented in~\citep{Waterhouse_2014}. All values taken at depth $z=500\;\textrm{m}$ are listed in \texttt{data/eddy\_diffusion/waterhouse\_2014.csv}. The procedure of computing mean in logarithmic scale gave $K_\mathrm{deep}=(1.1\pm0.3)\times10^{-5}\;\textrm{m}^2/\textrm{s}$.

\end{appendix}

\end{document}